\documentclass[lettersize,journal]{IEEEtran}
\usepackage{amsmath,amsfonts}
\usepackage{algorithmic}
\usepackage{algorithm}
\usepackage{array}
\usepackage[caption=false,font=normalsize,labelfont=sf,textfont=sf]{subfig}
\usepackage{textcomp}
\usepackage{stfloats}
\usepackage{url}
\usepackage{verbatim}
\usepackage{graphicx}
\usepackage{cite}

\usepackage{appendix}
\begin{document}%
\graphicspath{{/}}
\title{Visualizing distributions of vehicle trajectories through naturalistic environments}

\author{Benjamin T. Files, Laura R. Marusich, Mark. S. Dennison
\thanks{Benjamin T. Files, Laura R. Marusich, and Mark. S. Dennison are with DEVCOM US Army Research Laboratory}
\thanks{Distribution Statement A: Approved for public release; distribution is unlimited.}
}

\markboth{}%
{Files \MakeLowercase{\textit{et al.}}: Vehicle Trajectory Distribution}

\IEEEpubid{0000--0000/00\$00.00}
\maketitle

\begin{abstract}
Distributions of vehicle trajectories through mixed urban/rural environments are challenging to visualize for a number of reasons. To assess which candidate visualizations of trajectories might support better task performance across the course of practice, we conducted two online experiments with human participants. In each experiment, participants completed a trajectory interception task in one of five possible visualization conditions. In the first experiment (N=256), after substantial improvements in task performance due to practice, the spaghetti plot and density contour plot slightly out-performed two visualizations that showed a single most likely trajectory, with all four far out-performing a visualization that showed only the start- and end-points for each trajectory. Experiment 2 (N=250) used a more complex version of the task, with results indicating that the spaghetti and density contour visualizations substantially out-performed the others. Taken together, these findings illustrate the advantages of visualizations that explicitly represent the distribution of trajectories, rather than showing only a single most likely trajectory. The surprisingly similar performance of the spaghetti and density contour visualizations following practice suggest that performance differences among distributional displays might be short-lived when participants have the opportunity to learn from iterated task performance with feedback.
\end{abstract}


\section{Introduction}
\IEEEPARstart{U}{ncertainty} is an obligatory companion to estimates, including forecasts and predictions\cite{van_der_bles_communicating_2019}. Conveying the uncertainty associated with estimates can be challenging \cite{hullman_why_2020}, and conventional approaches to uncertainty visualization are often misunderstood by their audience \cite{belia_researchers_2005,padilla_review_2021}. Indeed, the nature of uncertainty is not always especially clear\cite{mason_noisy_2024}. Here we adopt the view that uncertainty visualization can be understood as distribution visualization\cite{kay_ggdist_2023}, which leaves out any number of unquantifiable aspects of uncertainty, but can, at least in theory, convey the quantifiable uncertainty associated with a given estimate.

Uncertainty visualization research has developed a number of categories of distribution visualizations. Summary displays, such as confidence intervals, provide some summary of the probability distribution. Distributional displays provide some representation of the distribution itself, as with density plots and quantile dot plots \cite{fernandes_uncertainty_2018}. Ensemble displays \cite{wang_visualization_2019} are a sub-category of distributional displays that convey the distribution by presenting a sample from the distribution; examples include scatter plots and hypothetical outcome plots\cite{hullman_hypothetical_2015}. 

Despite challenges in visualizing or otherwise conveying the relevant properties of an estimate’s probability distribution, doing so may be crucial to a range of tasks. Especially when an estimate might be combined with some other source or sources of information, knowing the uncertainty distribution enables optimal combination \cite{greis_uncertainty_2018}. Even when an individual estimate is the only source of information on which a decision is based, knowing the uncertainty distribution of the estimate might afford the user a well-calibrated expectation about the outcome of the decision.

Studies of uncertainty visualization often evaluate visualization approaches in terms of task performance of users who are experiencing the visualization for the first time. This approach is motivated in some cases by explicit goals of developing visualizations for general audiences; additionally, research indicates that individuals with more domain training and/or expertise do not show better task performance using uncertainty visualizations than novices \cite{grounds_probabilistic_2017,hoekstra_robust_2014,belia_researchers_2005}. However, specific practice with using uncertainty visualizations (along with feedback) can lead to improvements in task performance in a number of contexts
\cite{kusumastuti_practice_2023,files_practice_2024,fernandes_uncertainty_2018}. Thus, it is often useful to assess not only initial or average performance between conditions on tasks that involve the use of uncertainty visualizations, but also the differences in the time course of practice effects across repeated trials with feedback.

\IEEEpubidadjcol
In the present work we consider predictions of the complex trajectory a vehicle might take to get from one location to another. In featureless terrain, a vehicle might be expected to take a straight line from point A to point B, but in more complex terrains, there might be many potential decision points that lead to trajectories of roughly equivalent travel distance. Trajectory prediction in a complex environment leads to distributions of possible trajectories that are challenging to visualize. Summarization techniques based on averages can yield an invalid path
(e.g., going through a building or river), and even when a typical path can be identified as best representing the distribution, then the extent or variability in the distribution might still need to be represented. Numerous approaches have been proposed (for a review, see \cite{he_diverse_2019}) to support visual analysis of trajectory data, including 3-d spatiotemporal trajectories, and in cases in which each trajectory has many relevant attributes. Here we focus on a relatively simple case of 2-d trajectories in a complex environment.

We chose a task using distributions of vehicle trajectories through a naturalistic environment map, because this task poses a challenge to existing trajectory visualization approaches. Trajectory distributions of vehicles through a naturalistic map are not easily characterized by some overall central tendency, and the relevant scale of variability can vary over the map. Reasoning about the trajectory of a vehicle through a naturalistic environment is also intuitive, to some extent, so it’s possible that the task can be done with minimal visual assistance.

We designed a path interception task that would evaluate participants' understanding of vehicle trajectory distributions in different visualization conditions, and we provided feedback after each trial to facilitate learning from practice and to characterize how practice affected performance on these visualization approaches. Before describing the experiment and the visualization approaches we used, we first turn to related work that has considered visualizing trajectories and how they might apply to visualizing a distribution of possible vehicle trajectories through a naturalistic environment.

\subsection{Related Work}
Visualizing distributions of paths is important for several areas of application, including Neuroscience, Graph analytics, and storm risk communication. Visualization techniques have been developed to support reasoning over those distributions. We here briefly review closely related work. For a more comprehensive overview, see \cite{he_diverse_2019}.

Within Neuroscience, tracing the paths of bundles of axons (white matter) that support long-range connections in the brain is important for both research and clinical applications. The need to visualize these tracts along with uncertainty in the position and orientation of the bundles has given rise to various visualization techniques \cite{schultz_diffusion_2019}. White matter visualization involves visualization paths in 3-d, which makes it especially challenging relative to the movements of a vehicle on the ground, which typically defines a 2-d manifold in 3-d space. Uncertainty visualization affects clinical decision-making in this context\cite{siddiqui_effect_2024}. However, the role of practice on performance has not been evaluated, and estimates of tract location are typically locally unimodal, rather than branching potentially many times, as with vehicle trajectories.

Large, densely connected graph data arise in many fields, including air- and street-traffic monitoring, bioinformatics, and telecom/network monitoring applications \cite{he_diverse_2019}. Visualizing graph data poses challenges similar to those that arise in trajectory distributions, namely the need to visualize large numbers of spatially organized connections between nodes. The analogy is not perfect, as trajectory distributions describe continuous movement through space, whereas graphs comprise discrete nodes. On the other hand, trajectory distributions are often simplified through discretization and can be understood as connections between quasi-discrete spaces. In this application space, graphical bundling techniques that group similar edges into summaries are used to emphasize common patterns and central tendencies (e.g. \cite{van_der_zwan_cubu_2016}). However, it is not clear how these techniques aimed at central tendencies can also convey spread or dispersion.

A particularly well-studied and closely-related area is in visualizing storm path forecasts. Potential storm paths are generated with sophisticated weather models, and the resulting distribution of paths are used to inform high-consequence decisions about storm response and preparation. In contrast to the previously reviewed areas, visualizations of these data are sometimes aimed at the general public rather than domain experts. The familiar ‘cone of uncertainty’ visualization has been found to be less useful than ensemble visualization approaches\cite{ruginski_non-expert_2016} that render a subset of forecast trajectories as lines\cite{cox_visualizing_2013}. These so-called spaghetti plots do not easily facilitate visually extracting trends from the data, but building representative tracks from the ensemble produces a more visually coherent representation that also frees design space to intuitively add additional information to the visualization \cite{liu_visualizing_2019}. The present work draws most directly from storm track visualizations, although in the vehicle trajectory distribution context, the notion of a representative track is not well-defined, and local overplotting (as when, for example, many trajectories follow the same stretch of road) can make differentiating dense regions of the distribution from sparser ones difficult.

\subsection{Overview}
In this paper, we describe two experiments testing how visualizing a distribution of predicted trajectories affected performance on two versions of a trajectory interception task: one where participants place a fixed-radius circle with the goal to intercept as many predicted trajectories as possible, and another where the goal is to intercept trajectories that have not already been intercepted by another, pre-placed circle. Feedback was provided after each trial, so participants could learn from their experience and we could examine how different visualizations affected the time course of learning.

The primary distribution visualizations we used were a spaghetti plot visualization with non-linear alpha blending and a contour-discretized density plot as instances of an ensemble visualization and a distributional visualization, respectively. Based on the success of spaghetti plots in helping people understand storm trajectories \cite{ruginski_non-expert_2016,liu_visualizing_2019}, we expected this to support good performance, although this visualization presents a lot of highly detailed information that might overwhelm or take viewers a lot of effort to process. The contour density plot summarizes much of the detail in the distribution into an easier to grasp whole, but the abstracted details might be important for good task performance. For control visualizations we used one that showed the distribution of start and stop points of trajectories, one that showed a single most likely trajectory, and one that combined the start/stop point visualization with a single most likely trajectory. These controls were included to confirm that visualizing the trajectories was helpful for the task and to check whether visualization of the distribution was helpful relative to a highly summarized visualization.

Data and analysis code for these experiments are available online at \url{https://doi.org/10.5281/zenodo.23817442}.

\section{Experiment 1 Methods}
\subsection{Stimuli}
\begin{figure*}[!t]
	\centering
	\includegraphics[width=\textwidth,height=2.75in]{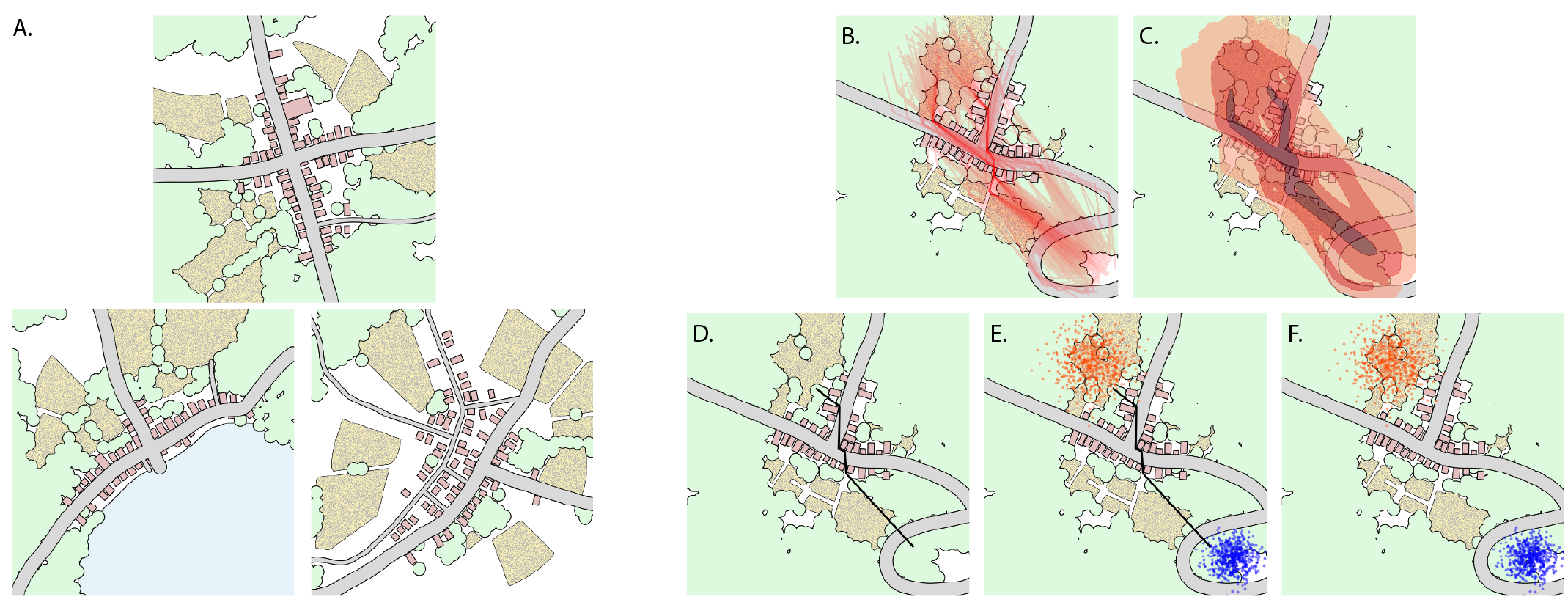}
	\caption{Stimuli. A.) Three example village maps with no trajectories shown. B.-F.) The visualizations used in Experiment 1. B.,C.) The spaghetti and contour visualizations take different approaches to showing the full distribution of trajectories. D., E.) The most-likely-only and most-likely (with start/stop) visualizations emphasize a single trajectory. F.) The start/stop visualization shows starts and stops, leaving the viewer to infer likely trajectories. }
	\label{fig-methods1}
\end{figure*}

We used an online Village Generator tool \cite{dolya_village_2025} to create map stimuli that included naturalistic placement and density of buildings, fields, forests, roads, bodies of water (rivers and lakes), and bridges. We generated a library of 240 maps consisting of 20 different examples of each combination of water options (coast, river, or none), road options (crossroads or highway) and development style (organic or gridded). We rendered these maps in a simple graphical style (see example maps in Fig. \ref{fig-methods1}, full library available at \url{https://doi.org/10.5281/zenodo.23779847}). For each map, we selected start- and stop- regions for trajectories such that there was more than one obvious, plausible route connecting points from the start to the stop.

To generate trajectories, we first defined the cost of traversing each type of terrain relative to traversing road, then we built a navigation mesh for each map, and finally we sampled trajectories that used the navigation mesh to connect a sampled start point to a sampled stop point. We assigned each of the navigable terrains a movement cost relative to travel on a road with a cost of 1 per unit distance. Fields were assigned to 1.1, so it costs 10\% more time to travel a given distance on a field compared to the cost of the same distance on a road. Open areas cost 1.3, and forested areas cost 2.0 per unit distance. Travel through water and buildings was prohibited. These numbers were selected to produce reasonable navigation behavior that encouraged road use without too heavily penalizing off-road shortcuts. To build a navigation mesh for each map, we used a modification to the improved Sparse Roadmap Spanners algorithm \cite{dobson_improving_2013} initialized with the map's road network. For additional details, see the supplementary material.

For each map, we generated 600 trajectories. We first drew a start point and stop point from the map’s respective start and stop regions. If any point fell on non-navigable terrain (inside a building or in water), then that point was replaced by a new sample. We then added a segment from those two points to the nearest node on the navigation mesh, accounting for the traversal cost of the terrain under the connecting segment. To find a path from the start node to the stop node, we took an iterative approach. At each node, the next node on the shortest path from the current node to the stop node was selected with probability .9. Otherwise, a different node that was closer to the destination than the current node was selected, if one existed. If none existed, the shortest path node was selected. This was repeated until the path reached the end node. The initial path was then simplified using the path partitioning algorithm described in \cite{lee_trajectory_2007}, which replaces sub-paths of multiple segments with a single segment if doing so reduces the overall path length.

To keep the length of the experimental task reasonable for participants, we down-selected our library of 240 maps to 84 by randomly selecting 7 of the 20 examples of each combination of map features. These selected maps, along with their respective trajectory distributions, were manually reviewed to ensure the maps and trajectory distributions were naturalistic, i.e. they were free of obvious defects or implausible layouts.

\subsection{Experimental task}
Our experimental task was framed around an environmental protection scenario, in which participants assume the role of forest rangers preventing illegal logging operations in ancient forests by using sensors to help find and inspect potentially illegal logging trucks. On each trial, participants view one of the 84 map stimuli, with their assigned visualization of the trajectory sample (see Fig. \ref{fig-methods1}, B-F). Participants use their mouse to click on the image at a location they think is likely to intercept the highest number of potential logging truck trajectories. A circle of radius 10 pixels appears at the clicked location and can be adjusted by re-clicking at a different location. After the location is finalized with a submit button, participants see a feedback screen showing the trajectories intersected by their response and the trajectories missed by their response. The feedback also shows the best response for that stimulus, along with the trajectories the best response intersected and missed, respectively. In the feedback screen, all illustrations use the participant’s assigned visualization. Additionally, text indicates the number of trajectories intersected and missed for the participant’s and the best response, respectively, as well as the ratio of their intersection count to the best intersection count expressed as a percentage. See the supplementary material for an example feedback image. 

\subsection{Finding the best response}
To evaluate participant responses on each map, relative to a best possible response, we needed to find the point on the map that intersected (came within 10 units of) the most trajectories in the map’s trajectory sample. This constitutes a search over a nondifferentiable continuous space with no guaranteed finite-time solution. To approximate a solution, we implemented two search approaches. One approach subdivided the map into overlapping grids and randomly sought the best solution in each grid square, stopping when the best solution had more intersections than there were paths passing through the remaining grid squares. This approach fails if the random search fails to find the best response within a grid. The other approach was graphical; each trajectory was dilated by 10 units to draw into a pixel mask representing the area on the map where a response would intersect that trajectory. The pixel masks for each trajectory were summed so the composite image represented the number of trajectories a response at a given pixel would intersect. The center of the pixel with maximum value was identified as the best response. In the case of ties, a response at the center of the largest blob of maximum values was selected. The best response for a map was the better of the responses found by these two methods. When both methods found a response with the same number of intersections, the graphical method’s response was chosen as the best.

\subsection{Visualizations}
For each map, we generated 5 different visualizations of the map’s sample of trajectories (see Fig. \ref{fig-methods1}). Two of these, spaghetti and density contour, represented the full distribution, while three of these, start/stop, most likely only, and most likely with start/stop, were control conditions representing some limited reduction of the distribution. Details of each visualization type follow.

\subsubsection{Distributional visualizations}
The spaghetti plot drew each trajectory with red lines using a custom alpha-blending function to make individual lines visible but to visually distinguish when multiple lines converged. The opacity function of the number of overlapping paths, n was:
\begin{equation}
	opacity(n)=min\left( r+(1-r)\sqrt{\frac{n}{m}}, 1.0\right)
\end{equation}
with the floor, r at 0.1 and the saturation point, m at 300 paths. This resulted in visible individual paths and visible differences in opacity as more paths overlapped. This function was developed through an iterative design process.

The contour density visualization was generated by computing a kernel density estimate over the extents of the trajectory sample on a regular grid with a stride of 1.25 units using an Epanechnikov kernel with bandwidth $10/\sqrt5$ for a radius of 10. The trajectories were subsampled into 60 segments, and segment endpoints were used in the kernel density estimate to approximate path density. The resulting density surface was discretized by contour lines at the 5th, 50th, and 90th percentile of the distribution of density values. The regions encompassed by the contour lines were filled with light, medium, and dark red, respectively, all with an opacity of 0.6.

\subsubsection{Control visualizations}
The start/stop visualization showed only the sample of starting points and ending points for the associated path sample. The start points and ending points were drawn as blue and red-orange dots, respectively, with opacity 0.1. Nothing in the visualization indicated the correspondence between the start and stop point for a given path.

The most likely only visualization showed a selected representative member of the map’s trajectory sample with a thick black line. To compute the representativeness of a given trajectory, we summed the local density at each point along the resampled trajectory using the same kernel described above. We selected a representative most likely path as the one with the highest cumulative local density. This approach ensured we were showing a valid path, which would not be the case with, e.g., a simple average of all the trajectories in the sample. The most likely with start/stop visualization was the combination of the start/stop points with the drawn most likely path.

\subsection{Procedure}
Participants were recruited using the online platform Prolific, and they received \$10 USD in compensation. Participants were restricted to those who reported being fluent in written English and were using a desktop, laptop, or tablet computer. These procedures were reviewed by the US Army Combat Capabilities Development Command (DEVCOM) Army Research Lab (ARL) Human Research Protection Program under protocol ARL 25-077 and determined to be exempt from Institutional Review Board oversight.

Data collection occurred in two waves, with the first wave of participants randomly assigned to one of spaghetti, density contour, or start/stop conditions. Participants in the second wave were randomly assigned to either most likely only or most likely with start/stop. During the second wave, six participants were assigned to the conditions in the first wave, due to a programming error.

In total, data for Experiment 1 comprised 256 participants, median age 31.5 (range 18-78), 130 self-reported female, 126 self-reported male. Condition assignment was 51, 53, 52, 50, 50 for spaghetti, density contour, start/stop, most likely only, and most likely with start/stop, respectively.
 
After giving informed consent and being assigned to a visualization condition, participants read instructions for the task. The instructions explained the assigned visualization (with images showing an example stimulus), the feedback, and how the score would be computed, along with an image showing example feedback.

Following the instructions, participants passed a comprehension check consisting of four multiple choice questions. Three of the questions were about the task and were common to all participants, and one question was about the assigned visualization. Any incorrect responses received corrective feedback. Participants could try as many times as they needed to pass the comprehension check.

After the comprehension check, the main task began. 
Participants responded to a total of 84 trials/maps, with the trial order randomized for each participant. Afterwards, they responded to four exit questionnaire items asking them for their age in years and about their experience with the instructions and the task. 

\subsection{Analysis}
\subsubsection{Bayesian hierarchical zero/one-inflated beta regression}
Performance on each trial was characterized as the ratio between the number of paths intersected by the participant’s response and the best response. This ratio could be zero if the participant’s response missed all trajectories; it could be one if it intersected the same number as the best response, or it could be some value in between. We analyzed performance data using Bayesian hierarchical zero/one-inflated beta regression (ZOIB\cite{ospina_inflated_2010}). ZOIB is a mixture model among a process that generates a zero response, another process that generates a one response, and a third process that generates a draw from a beta distribution, with mixing parameters $p_0$ and $p_1$, so the probability of a given response score, R is:
\begin{equation}
	p(R)=\begin{cases}
		p_0 & if R=0\\
		p_1 & if R=1\\
		\left(1-p_0-p_1\right)\mathcal{B}(R\mid\mu,\phi) & otherwise
	\end{cases}
\end{equation}
	
The top-level parameters of this model are the zero-inflation parameter $p_0$, the one-inflation parameter $p_1$ (modeled as $p_1=(1-p_0)p_{1\mid\neg 0}$), and the two parameters of the beta distribution; we used the mean $\mu$, and sample size (or more concisely, precision) $\phi$ parameterization to facilitate interpretation. Because we are interested in how performance changes with practice, we used an exponential learning function to represent how these top-level parameters change over time:
\begin{equation}
	f(t\mid\pi,\delta,\alpha)=\pi-\delta\left(1-e^{-\alpha t}\right)
\end{equation}

This function has an asymptotic value, $\pi$, which accounts for the eventual value of the function after (infinite) practice. The parameter $\delta$ accounts for the total amount of change, and the rate parameter, $\alpha$, accounts for how quickly the function approaches asymptote. For modeling, $t$ ranged from 0 at the start of the experiment to 1 at the end of the experiment.

Each of the top-level parameters changed with time following the exponential learning function defined above and using link functions. The logit link function was used for parameters that range from 0-1, ($p_0$, $p_{1\mid\neg 0}$, $\mu$) and $log(\phi-1)$ was used to limit the parameter to values $>1$. Additionally, each of these top-level parameters had a random effect of stimulus, modeled as drawn from normal distribution with mean zero and a standard deviation drawn from a half standard normal prior. Each of the remaining parameters of these exponential learning functions have a common offset and random effect of condition and of participant, where the random effects are normal with standard deviation parameters having a half-standard normal prior.

Priors for the common offset of the $\pi$ parameter are normal with mean zero and standard deviation $\sigma=3$ and are normal with mean zero and standard deviation $\sigma=2$ for $\delta$ and mean zero and standard deviation $\sigma=1$ for $log(\alpha-1)$. These priors were selected to be weakly informative \cite{gabry_visualization_2019} and to favor shrinkage toward a common mean when possible.

\subsubsection{Fitting}
This model was implemented in Stan \cite{stan_development_team_stan_2025} and fit using the no u-turn sampler \cite{betancourt_identifying_2016} implemented in \texttt{cmdstan} \cite{stan_development_team_cmdstan_2025} using the \texttt{cmdstanpy} \cite{stan_development_team_cmdstanpy_2025} interface. We used four independent chains randomly initialized in the range [$-0.15, 0.15$] with 3000 warmup iterations and 3000 sampling iterations per
chain and an adapt delta of 0.95. All fits had no divergent transitions, with effective bulk and tail (2.5\%-97.5\%) effective sample size \textgreater 400, and split r-hat values \textless 1.02 for all parameters, respectively.

\section{Experiment 1 Results}
\begin{figure}[!tb]
	\centering
	\includegraphics[width=\columnwidth, height=2.5in]{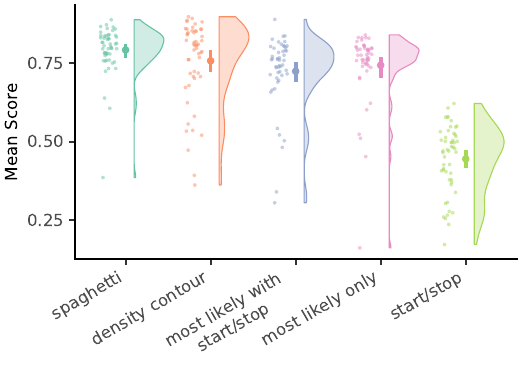}
	\caption{Overall average performance data for Experiment 1. Small dots show individual participant averages, and the larger dots show group averages with 95\% confidence intervals computed using a percentile bootstrap}
	\label{fig-e1means}
\end{figure}

Overall average scores (i.e. average ratio of the trial response score to the best response score) for Experiment 1 appear in Fig. \ref{fig-e1means}. Overall mean and 95\% percentile bootstrap confidence intervals were 0.793 [0.77, 0.81], 0.758 [0.72, 0.79], 0.725 [0.69, 0.75], 0.744 [0.71, 0.77], and 0.445 [0.42, 0.47] for spaghetti, density contour, most likely with start/stop, most likely only, and start/stop conditions, respectively. Overall, 4.3\% of responses were as good as the best response, and 1.4\% of responses intersected no trajectories.

\begin{figure*}[!tb]
	\centering
	\includegraphics[width=\textwidth]{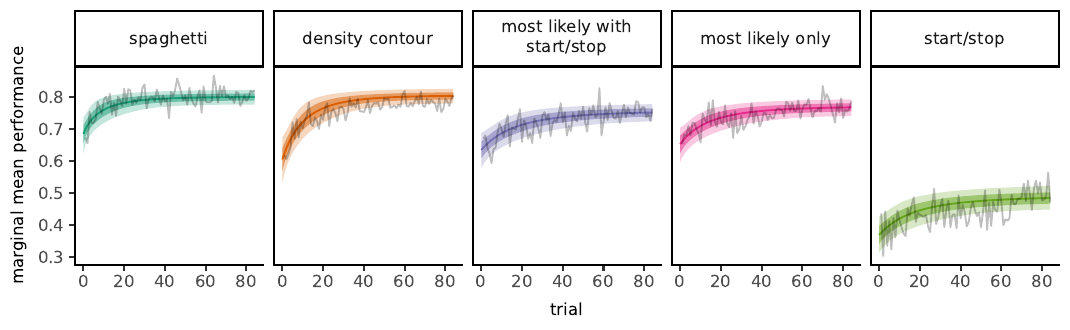}
	\caption{Posterior summaries of marginal mean performance over time in Experiment 1. Heavy lines show the mean of the posterior distribution. Darker and lighter bands around the mean show a central 66\% and 95\% credible interval, respectively. The gray line shows raw average data, which does not correct for the effects of stimulus or participant. }
	\label{fig-e1emm}
\end{figure*}

To account for scores of zero, scores of one, and the effect of practice, we modeled the data using hierarchical ZOIB with exponential learning. Here, we focus on the posterior distribution of estimated marginal mean performance:
\begin{equation}
	\text{emm performance} = p_1 + \mu\left(1-p_1-p_0\right)
\end{equation}
which illustrates the expected value of performance over time for an average participant on an average-difficulty stimulus (Fig. \ref{fig-e1emm}).
\begin{figure}[!tb] 
	\centering
	\includegraphics[width=\columnwidth]{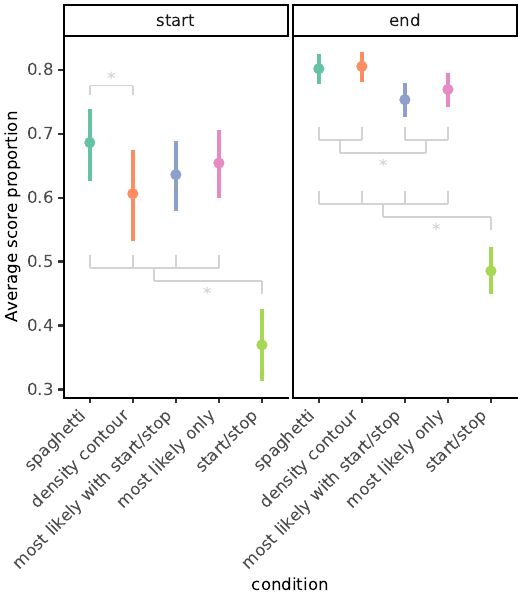}
	\caption{Expected marginal mean and 95\% credible interval of performance at the start and end of Experiment 1. Brackets with stars indicate groups in which the 95\% credible interval of the pairwise difference does not include zero. }
	\label{fig-e1emmss}
\end{figure}

Marginal mean performance at the start and end of the experiment are shown in Fig. \ref{fig-e1emmss}. Performance with the start/stop condition was markedly worse than with the other four conditions both initially and at the end of the experiment. For the start/stop condition, initial expected marginal mean performance was 0.377 [95\% Credible interval 0.32, 0.43] and was 0.701 [0.65, 0.75], 0.625 [0.56, 0.69], 0.643 [0.59, 0.69], and 0.662 [0.61, 0.71] for spaghetti, density contour, most likely with start/stop, and most likely only, respectively. 
At the end of the experiment, for start/stop, final expected marginal mean performance was 0.485 [95\% credible interval 0.45, 0.52] and was 0.801 [0.78, 0.82], 0.805 [0.78, 0.83], 0.753 [0.73, 0.78], and 0.769 [0.74, 0.79] for spaghetti, density contour, most likely with start/stop, and most likely only, respectively.

Setting aside the start/stop condition, the contour condition was associated with the worst initial performance, but by the end of Experiment 1, participants in the spaghetti and contour visualization had equivalent performance that was better than the performance of participants in the most likely with start/stop and most likely only conditions with a difference between contour and most likely with start/stop and contour and most likely only of -0.052 [-0.08, -0.02] and -0.036 [-0.07, -0.01], respectively.

Expected marginal mean performance encompasses all the parameters of the ZOIB model except the precision parameter, $\phi$, of the beta distribution. The time course of the precision parameter appears in the supplementary material. Although there are differences in time course, ultimately precision for the start/stop condition remained low at at 1.867, [95\% credible interval 1.66, 2.12], while the other conditions’ precisions were higher at 6.135 [5.06, 7.44], 6.533 [5.26, 8.07], 5.875 [4.52, 7.27], and 5.816 [4.61, 7.18] for spaghetti, density contour, most likely with start/stop, and most likely only, respectively.

\section{Experiment 1 Discussion}
By far the worst performance came from participants using the start/stop visualization. This visualization only shows the distributions of trajectory start points and trajectory end points, leaving it to the participant’s understanding of the trajectory generation process to fill in the middle. The relatively low performance of participants using this visualization suggests that some explicit representation of trajectories is necessary for good performance on this task. Participants exhibited some learning with practice using the start/stop visualization, and it appears to plateau, suggesting further practice might not improve performance. However, the raw average performance data hints at a possible second phase of learning partway through the course of practice. Our statistical model does not explicitly handle multi-phase learning, so additional modeling (along with a longer experiment) might reveal more performance gains with practice. Given the low level of performance associated with the start/stop visualization relative to the others, it seems unlikely that additional practice would overcome this performance gap.

Across conditions, we observed substantial improvements in task performance over time with practice. The amount of improvement differed between different visualizations. Most notably, the contour visualization had substantially worse initial performance than the spaghetti plot visualization and equivalent to the two most likely visualizations, but by the end of the experiment performance was essentially equivalent to that of the spaghetti plot and better than the others. 

If we only considered initial performance, we might conclude that the density visualization was too abstract or too coarsely summarizing to support effective task performance, while the spaghetti plot offered a more intuitive understanding of the distribution. However, by observing the full learning curve, we can suggest that any relative shortcomings of the density visualization could be overcome with practice, so that any other advantages of a density visualization need not be discarded. As a practical example of an advantage of the contour plot over the spaghetti plot, many data visualization systems support drawing shapes with a given color and opacity, but many do not (easily) support the custom alpha blending used in our implementation of the spaghetti plot.

By the end of the experiment, the two distributional displays supported better performance than the most likely with start/stop and most likely only conditions, but by only a small amount. The task in Experiment 1 required participants to find a spot that intersected the most possible trajectories. Doing this task only required participants to consider a localized high density of trajectories and could be done without considering the broader context. As such, performance on this relatively simple and lower-context task might represent a best-case scenario for the most likely path visualizations. In Experiment 2, we turned to a different task to see how these visualizations supported task performance when the task demanded a more holistic understanding of the trajectory distribution. 

\section{Experiment 2 Method}
\begin{figure*}[!t] 
	\centering
	\includegraphics[width=\textwidth]{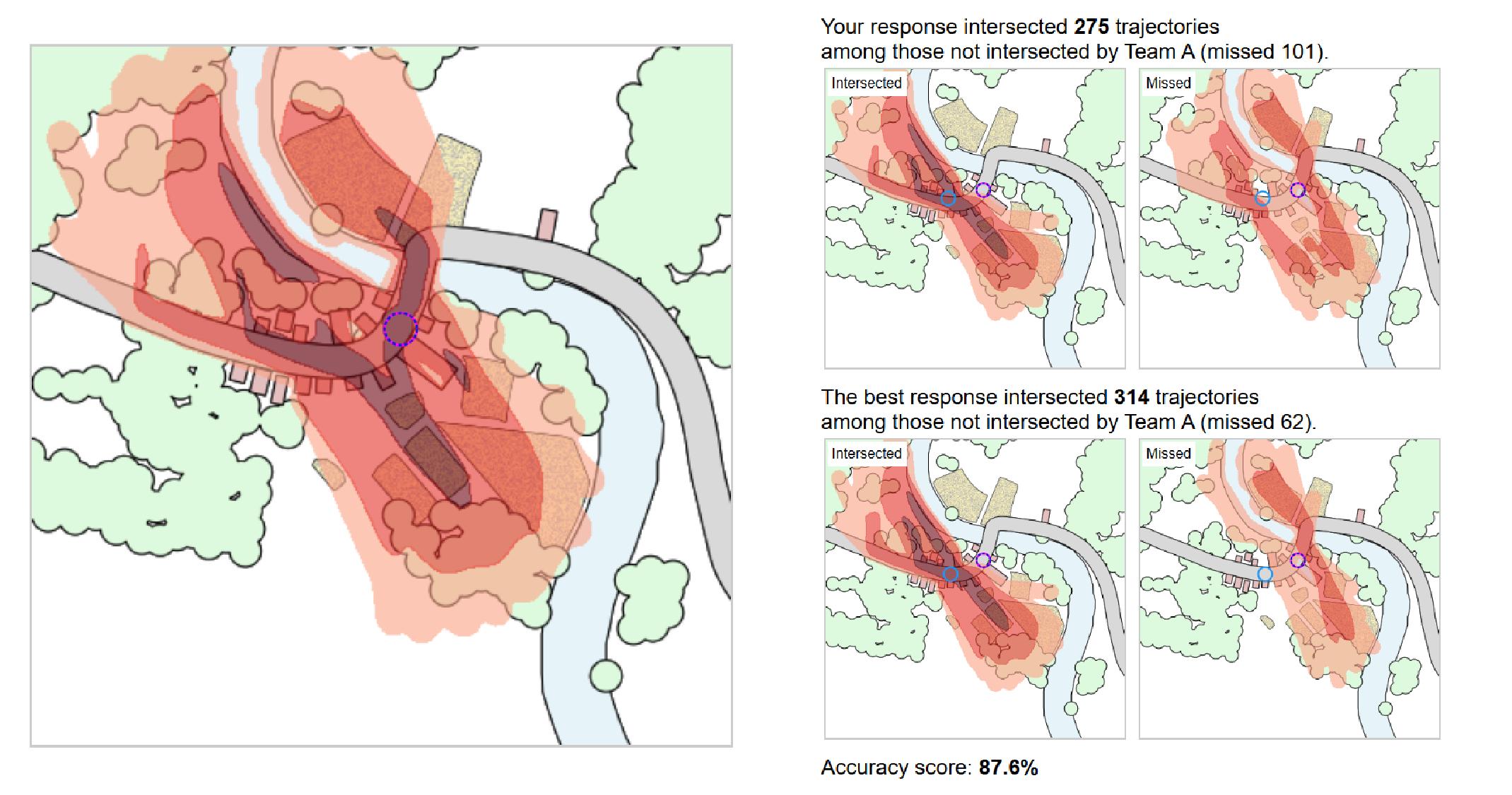}
	\caption{Experiment 2 stimulus and feedback. Left, an example stimulus image using the density contour visualization. The magenta and dark blue circle is the fixed location of Team A; participants could not move that circle. Right, a feedback screen showing in the top row a participant response (the light blue circle) and the trajectories it intersected and missed among those not intersected by Team A. The bottom row shows the best response and the trajectories it intersected and missed among those not intersected by Team A.}
	\label{fig-e1method}
\end{figure*}

The method of Experiment 2 was identical to Experiment 1, except we used a modified task that required a more detailed understanding of the distribution of trajectories compared with Experiment 1. We added to the Experiment 1 stimuli a distinctive circle indicating the location of "Team A" (Fig. \ref{fig-e1method}). The cover story and instructions added that Team A had already chosen a location, and the participant’s task was to position Team B to maximize the chance that the logging truck would be intercepted by either Team A or Team B.

Team A locations were selected to ensure many remaining trajectories for Team B to intersect while also representing a natural human choice in the context of the specific map. We derived these location selections from participant responses in Experiment 1. The median score in the spaghetti or density contour conditions for a given map was computed, and then a response that achieved that median score of a participant in any of the spaghetti, density contour, or start/stop conditions was selected. If no response achieved the median score, then the one with the closest score to the median was selected. In the case of ties, one was selected randomly. The Team A position choice was made once per map, so all participants in Experiment 2 saw the same Team A location for a given map. Participants were not informed how the location of Team A was chosen. 

Scoring for Experiment 2 was similar to Experiment 1, except that any trajectories intersected by Team A were not included in either hits or misses. With the location of Team A fixed per map, we computed (using the same method as in Experiment 1) the best location for Team B. Accordingly, feedback showed trajectories intersected by the response but not intersected by Team A as hits and showed trajectories intersected by neither Team A nor Team B as misses. Score was again calculated as the ratio of the participant’s hits to the best response’s hits.

\subsection{Procedure}
Participants (N=250, median age 29 range [18, 71], 94 self-reported female, 155 self-reported male, 1 declined to state) were recruited from Prolific. Inclusion criteria were fluency with written English, and using a desktop, laptop, or tablet computer. Participants from Experiment 1 were excluded from participating in Experiment 2. Data collection occurred in one wave with 50 participants randomly assigned to each of the five visualization conditions: spaghetti, density contour, start/stop, most likely with start/stop, and most likely only. Participants gave informed consent, viewed instructions, passed a comprehension check, did 84 trials of the task (with map order randomized per participant), and responded to an exit questionnaire. Participants received \$10 USD. These procedures were reviewed by the DEVCOM ARL Human Research Protection Program under protocol ARL 26-012 and determined to be exempt from Institutional Review Board oversight.

\section{Experiment 2 Results}
\begin{figure}[!tb]
	\centering
	\includegraphics[width=\columnwidth, height=2in]{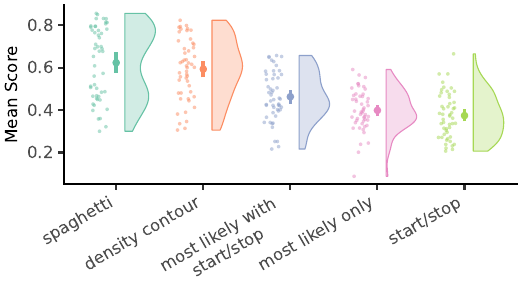}
	\caption{Overall average performance data for Experiment 2. Small dots show individual participant averages, and the larger dots show group averages with 95\% confidence intervals computed using a percentile bootstrap.}
	\label{fig-e2mean}
\end{figure}

Overall average score (ratio of the number of trajectories intersected by the response to the number of trajectories intersected by the best response, excluding trajectories intersected by Team A’s circle) for Experiment 2 appear in Fig. \ref{fig-e2mean}. Overall mean and 95\% percentile bootstrap confidence intervals were  0.623 [0.57, 0.67], 0.593 [0.55, 0.63], 0.463 [0.43, 0.49], 0.399 [0.37, 0.42], and 0.374 [0.35, 0.40] for spaghetti, density contour, most likely with start/stop, most likely only, and start/stop, respectively.
Overall, 7.2\% of trials achieved a score of 1.0, and 6.8\% of trials scored 0.0, intersecting no trajectories not already intersected by Team A.

\begin{figure*}[!tb]
	\centering
	\includegraphics[width=\textwidth, height=2in]{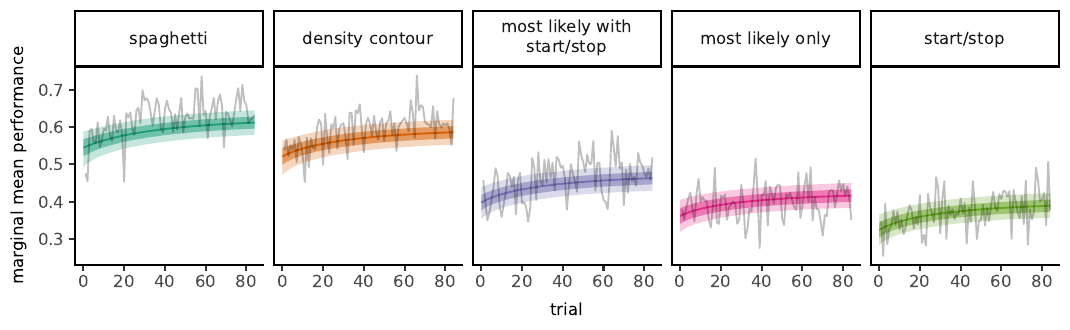}
	\caption{Posterior summaries of marginal mean performance over time in Experiment 2. Heavy lines show the mean of the posterior distribution. Darker and lighter bands around the mean show a central 66\% and 95\% credible interval, respectively.}
	\label{fig-e2emm}
\end{figure*}

\begin{figure}[!tb]
	\centering
	\includegraphics[width=\columnwidth, height=4in]{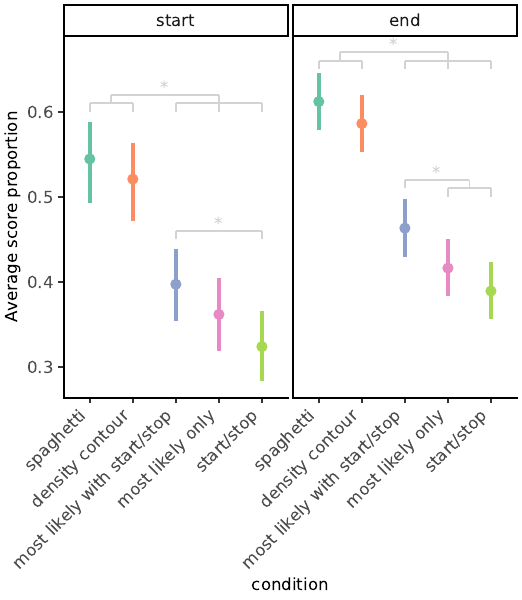}
	\caption{Expected marginal mean and 95\% credible interval of performance at the start and end of Experiment 2. Brackets with stars indicate groups in which the 95\% credible interval of the pairwise difference does not include zero.}
	\label{fig-e2contrast-startend}
\end{figure}

We used the same modeling approach as with Experiment 1. Fig. \ref{fig-e2emm} shows the modeled time course of expected marginal mean performance over time for Experiment 2, and Fig. \ref{fig-e2contrast-startend} shows performance just at the start end end of the experiment. 

Performance with the spaghetti and contour conditions was markedly better than the other three conditions throughout the experiment. At the start, performance was 0.547 [95\% credible interval 0.50, 0.59], 0.524 [0.48, 0.57] for spaghetti and density contour, respectively, and 0.401 [0.36, 0.44], 0.365 [0.32, 0.41] and 0.327 [0.29, 0.37] for most likely with start/stop, most likely only, and start/stop, respectively.
At the end, performance was 0.612 [0.58, 0.65] and 0.586 [0.55, 0.62] for spaghetti and density contour, respectively, and 0.463 [0.43, 0.50], 0.416 [0.38, 0.45], and 0.389 [0.36, 0.42] for most likely with start/stop, most likely only, and start/stop, respectively.
Compared to Experiment 1, performance over time changed less in Experiment 2. 

In addition to spaghetti and contour having better performance than the other three conditions, the contrasts also reveal that by the end of Experiment 2, most likely with start/stop had a small advantage over both most likely only (mean difference -0.047 [-0.08, -0.01]) and start/stop (mean difference -0.074 [-0.11, -0.04]).

Precision for all conditions (see supplementary materials Fig. S8) was low relative to Experiment 1 and did not change much, ending the experiment at 2.117 [1.86, 2.41], 2.307 [2.01, 2.66], 1.801 [1.62, 2.02], 1.820 [1.63, 2.04], and 1.803 [1.62, 2.02] for spaghetti, contour, most likely with start/stop, most likely only, and start/stop, respectively.

\section{Experiment 2 Discussion}
The task in Experiment 2 was more challenging, resulting in relatively lower overall performance in Experiment 2 compared to Experiment 1. Although the tasks had similarities, the goal of intersecting as many trajectories as possible that were not already intersected by the Team A location was a conditional reasoning task that could be done effectively only by considering the entire trajectory distribution, rather than focusing on a local maximum as in the task for Experiment 1.

Experiment 2 results showed a much larger advantage of the spaghetti and contour visualizations over the others compared with Experiment 1. This is consistent with the expectation that the task for Experiment 2 would more heavily tax a holistic understanding of the distribution of trajectories. Also supporting that interpretation is that the visualizations focused on a single most likely outcome were more similar to the start/stop visualization, suggesting that performance with all of those visualizations might have relied to a large extent on the participant’s ability to reason about likely trajectories.

Although at a much smaller scale, there were differences among the performance for the three worse-performing visualizations. Notably, the most likely with start/stop visualization that included all start- and stop-points outperformed the most likely only visualization without the start- and stop-points. This advantage to seeing the distribution of end-points over only seeing the most likely trajectory hints that participants were able to do some amount of reasoning about the overall distribution, even if this advantage was very small compared to the advantage of visualizing the distribution of trajectories.

The learning effects on marginal mean performance were small and fairly consistent across visualization conditions. Unlike in Experiment 1, the learning curves in Experiment 2 do not show a clear plateau. It is possible that with more experience doing the task, participants might have learned more, and that this learning could be different for the different visualizations. Within the confines of this experiment, however, the effects of practice are fairly uniform across visualizations in terms of marginal mean performance. In contrast to Experiment 1, conducting this experiment without practice and feedback would have led to lower estimates of task performance but the same conclusions about the relative performance of visualizations. The narrower credible intervals at the end of the experiment might support more confidence in those conclusions, however.

\section{General Discussion}
To briefly summarize the results of Experiments 1 and 2, we found that visualizations of distributions support better performance in our trajectory interception tasks than visualizations that left the trajectory distribution implicit. We found evidence that practice improved performance over time, but in Experiment 1 the improvement was not equivalent for different visualization approaches, supporting the view that different visualizations support different levels and rates of learning.

\subsection{Design Implications}
In Experiment 1, we found a relatively small performance advantage of the two distributional displays (spaghetti and density contour visualizations) over the two displays showing a single most likely path. Based on this finding, one might argue that a straightforward estimate of the most likely trajectory is good enough; the trade-off in complexity of communicating a whole distribution is not worth a tiny performance gain. When a trajectory-based task is sufficiently simple and depends on identifying some local maximum, then a single-most-likely path visualization might support task performance that is good enough.

The results of Experiment 2 complicate this recommendation, however. The difference between the task in Experiment 1 and Experiment 2 was the extent to which a more holistic understanding of the trajectory distribution was relevant. Results of Experiment 2 showed a relatively large advantage of the distributional displays over the most-likely visualizations. This suggests that for more complex interactions with trajectory distributions, a distributional display might be necessary. Based on this, we might recommend defaulting to distributional displays, especially in practical applications where the display might be used and incorporated in future tools or task aids beyond those originally imagined.

An additional potential advantage of distributional displays over ones that show a single estimate, are that a distributional display might provide some reasonable expectation of the absolute level of performance of a given decision. We evaluated participant responses in relation to the best possible response given the situation, but in practical applications it might also be relevant to think about outcomes in terms of absolute performance. In our cover story, knowing you deployed the interception team to the best location might need to be combined with knowing that the best location is still only associated with a low chance of intercepting the logging truck.

By providing a sense of the absolute performance of a location given the trajectory distribution, a distributional display could provide the opportunity for well-calibrated expectations about performance. This could lead to calibrated trust in the system or tool that generates the trajectory distributions\cite{marusich_trust_2025,wall_trust_2024,lee_trust_2004,marusich_uncertainty_2024}. We did not gather any measures of subjective trust or provide any alternative to using the assigned visualization to do the task that could implicitly indicate some level of trust in the system, so this benefit of distributional displays even in the simpler task of Experiment 1 remains hypothetical. 

Future work will need to evaluate the possibility that effective distributional displays better foster calibrated trust than do displays of a single most likely outcome, even when both display types effectively support task performance. Past work comparing probabilistic vs. deterministic forecasts have shown that probabilistic forecasts mitigate loss in trust when predicted results do not verify \cite{joslyn_uncertainty_2012} and even boost trust when subsequent forecasts are inconsistent \cite{burgeno_impact_2023}. Other work has highlighted the importance of the uncertainty visualization’s design on trust and that it does not necessarily comport with accuracy of interpretation \cite{padilla_multiple_2022}. Additional work is needed to understand how trust and accuracy of interpretation might evolve with practice.

\subsection{Practice and learning}
We designed these experiments with the explicit goal of characterizing performance changes over time along with feedback designed to support improvements. We noted that the results of Experiment 1 might have supported different conclusions if we had observed only performance before practice or only performance after practice. We provided instructions, examples, and a comprehension check in an attempt to ensure alignment between participants' and experimenters' understanding of the task \cite{hullman_underspecified_2025,sarma_tasks_2024}, but participant performance still improved substantially over time. Some amount of this improvement is likely attributable to participants coming to better understand the task, but this might encompass learning other task-relevant skills as well.

Doing a task based on visualized information involves several cognitive processes, from extracting information from the visualization, manipulating that information in working memory, and arriving at some decision\cite{padilla_decision_2018}. Improvements over time, as observed here, could be due to improvements in any of those steps. Although we cannot draw conclusions about what processes improved over time in our experiments, the different improvements associated with different visualization conditions suggest some amount of visualization specificity. One way to explore what processes are (or are not) improved with practice is to assess transfer of learning, which we leave for future work.

All participants received feedback after every trial; without a with-feedback and a without-feedback condition, we cannot conclude that the feedback played a causal role. Past work using graphics to illustrate the historical performance of a forecast found that these verification graphs helped participants better understand forecasts relative to participants who did not view the verification graphs \cite{joslyn_benefits_2013}. The verification graphs provide users an opportunity to better understand the relationship between a forecast and the realized outcome, which might provide some of the same benefits as practice with feedback. However the same work notes that mere exposure to a visualization did not reduce errors in the same way that experience did, which is consistent with the view that effective practice should be active.

This work joins a developing body of work that explicitly characterizes the effects practice on tasks involving uncertainty visualizations.
As noted, the present work does not account for what skills or cognitive processes might be improving, and not all practice effects will be of interest to all researchers. That improvements took place over minutes, rather than hours or days, suggest this learning is task-related instead of perceptual \cite{karni_time_1993,shibata_twostage_2014}. In this paradigm, task related learning encompasses processes including figuring out the experiment interface, discovering misunderstandings of the task, exploring different strategies for accomplishing the task, and better understanding the relationship between the visualization and the underlying data generating model.
Even if such learning is not of interest, measuring such effects can help control for those effects and allow researchers to isolate or contextualize their findings of interest.

\subsection{Spaghetti and contour density plots}
Setting aside the already noted learning effect differences, performance with the spaghetti and contour plots were otherwise similar. This similarity is a bit surprising, given the differences in the visualizations' construction. The spaghetti plot drew all the trajectories in the sample, which provides a direct representation of all the information needed to do the task. The contour visualization, in contrast, summarizes away many of the details of the distribution. The strengths and drawbacks of these visualizations are not the same, although in this case they resulted in similar performance.

A disadvantage of spaghetti plot visualizations was exposed in the context of storm track forecasting was that participants gave undue weight to realized individual tracks, believing a location an isolated track happened to pass over was in more danger than a nearby location \cite{padilla_effects_2017,padilla_powerful_2020}, a form of deterministic construal error \cite{joslyn_visualizing_2021}. This drawback is unlikely to have played a major role in our experiments for two main reasons. First, both experiments tasked participants to find regions with relatively high density of trajectories, so interpreting isolated trajectories was less relevant. Second, the visualized sample in the stimulus was the same sample used in evaluation, so the locations of individual trajectories were directly relevant to task performance.

A design challenge for spaghetti plot visualizations is how to ensure that individual traces are perceptible while simultaneously allowing for the number of overlapping traces in high-density regions to be perceived. We used non-linear alpha blending in an attempt to address this challenge, but the function we used was ad hoc. It is possible that different blending functions might have led to better performance for the spaghetti plots on this task.

Contour plots can encourage an interpretation error, in that regions within a given contour are visualized as identical, but these regions are not actually homogenous \cite{padilla_decision_2018}. This error would seem relevant to our task, as the highest density regions on the contour plots were not small enough to identify the best response without further thought and interpretation. Furthermore, the contours were derived from a kernel density estimate, which spatially smooths the sample and obscures the locations of individual trajectories in the sample. Despite these drawbacks that pertain directly to our experimental tasks, performance with the contour plot was similar to performance with the spaghetti plot. 

\section{Conclusion}
Trajectory forecast visualization is relevant to areas including traffic management, natural resource preservation and tracking, urban planning, law enforcement and military applications \cite{he_diverse_2019}. Especially in cases in which the trajectories are complex and constrained, trajectory distributions will be multi-scale and multimodal. In those cases, visualization can be challenging. Here across two tasks differing in the degree to which trajectories need to be considered holistically, we show that two approaches to trajectory visualization, a spaghetti plot and a density contour plot, out-perform visualizations that emphasize a single most likely trajectory or that show the distribution of starting and ending points, leaving the trajectories to the reasoning of the user. Although this performance advantage was relatively small in Experiment 1, we argue that even in similar cases where such an advantage might not be worth the effort of visualization distributions, doing so potentially offers advantages in trust calibration and extensibility to future situations where visualizing the distribution might be crucial.

These experiments were designed to characterize how performance changes over time with feedback. Participant performance did substantially improve over time, but not the same amount or at the same rate across visualizations, at least in Experiment 1. Characterizing how practice affects performance over time enables a fuller understanding of the relative performance of these different visualizations.

\bibliographystyle{IEEEtran}
\bibliography{TrajVizMS}

\newpage
\vfill

\clearpage
\renewcommand{\appendixpagename}{Supplementary Material}
\twocolumn[
\begin{@twocolumnfalse}
	\begin{center}
		{\Huge Supplementary Material \par}
	\end{center}
	\vspace{1.5em}
\end{@twocolumnfalse}
]
\renewcommand{\thefigure}{S\arabic{figure}}
\setcounter{figure}{0}

\renewcommand{\thesection}{S\arabic{section}}
\setcounter{section}{0}

\title{Visualizing distributions of vehicle trajectories through naturalistic environments: Supplementary Material}

\maketitle

\section{Terrain Generation details} 
\subsection{Terrain Types}
\begin{figure}[!tb] 
	\centering
	\includegraphics[height=1.3in]{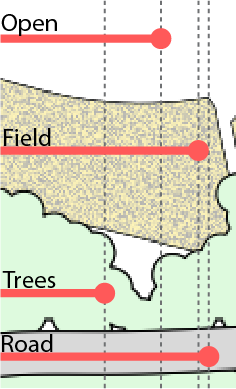}
	\caption{Illustration of terrain travel costs. Red lines show travel distances associated with a fixed cost on each terrain. }
	\label{fig-terrain-cost}
\end{figure}

The Village Generator maps produce different kinds of navigable terrain—including forested areas, agricultural fields, roads, and open areas—as well as non-navigable terrain: water and buildings. To generate routes through these maps that a vehicle might follow, we assigned each of the navigable terrains a movement cost relative to travel on a road with a cost of 1 per unit distance (Fig. \ref{fig-terrain-cost}). Fields were assigned to 1.1, so it costs 10\% more time to travel a given distance on a field compared to the cost of the same distance on a road. Open areas cost 1.3, and forested areas cost 2.0 per unit distance. These numbers were selected to produce reasonable navigation behavior that encouraged road use without too heavily penalizing off-road shortcuts.

\subsection{Navigation meshes}
To build a navigation mesh for each map, we used the improved Sparse Roadmap Spanners algorithm \cite{dobson_improving_2013} with three modifications. This builds a navigation mesh by randomly sampling a point on the map and then evaluating whether incorporating that point into the navigation mesh improves the mesh by providing access to a previously inaccessible part of the map or substantially shortening available paths between existing nodes. We made three modifications to the standard implementation to shorten runtime at the expense of the asymptotic guarantees the unmodified algorithm makes. First, we initialized the navigation mesh with the map’s road network and with points just outside the corner of each building. Second, we omitted some shortcut-finding parts of the algorithm. Third we stopped after 10k iterations. This resulted in navigation meshes with good coverage and enabled route finding that looked reasonable.

\section{Experiment 1 Feedback}
\begin{figure}[!tb] 
	\centering
	\includegraphics[width=\columnwidth]{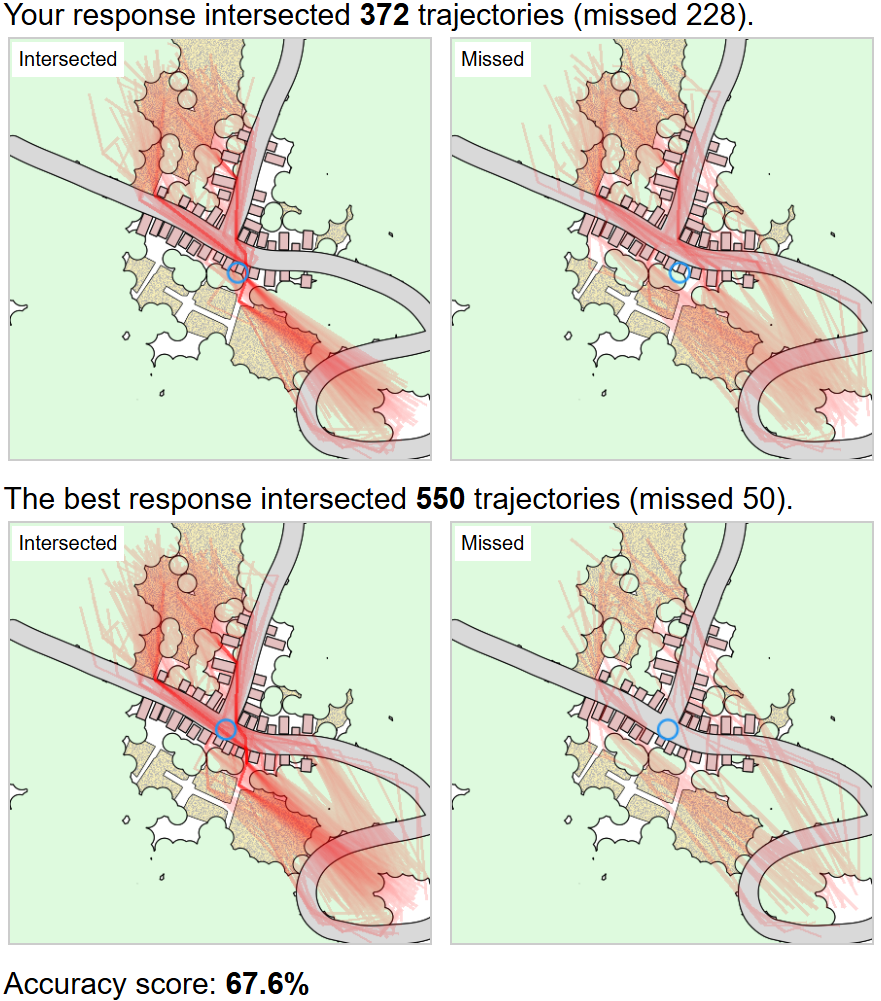}
	\caption{Feedback example for Experiment 1. }
	\label{fig-e1feedback}
\end{figure}

Feedback showed the response location and a visualization (using the participant's assigned visualization condition) of the trajectories that were intersected by the response (hits) and that were not intersected by the response (miss). The feedback also showed the best response and the hits and misses associated with that response. An example feedback images using the spaghetti condition appears in Fig. \ref{fig-e1feedback}.

\section{Analysis}
ZOIB is a mixture model among a process that generates a zero response, another process that generates a one response, and a third process that generates a draw from a beta distribution, with mixing parameters $p_0$ and $p_1$, so the probability of a given response score, R is:
\begin{equation}
	p(R)=\begin{cases}
		p_0 & if R=0\\
		p_1 & if R=1\\
		\left(1-p_0-p_1\right)\mathcal{B}(R\mid\mu,\phi) & otherwise
	\end{cases}
\end{equation}
	
The top-level parameters of this model are the zero-inflation parameter $p_0$, the one-inflation parameter $p_1$ (modeled as $p_1=(1-p_0)p_{1\mid\neg 0}$), and the two parameters of the beta distribution; we used the mean $\mu$, and sample size (or more concisely, precision) $\phi$ parameterization to facilitate interpretation. Because we are interested in how performance changes with practice, we used an exponential learning function to represent how these top-level parameters change over time:
\begin{equation}
	f(t\mid\pi,\delta,\alpha)=\pi-\delta\left(1-e^{-\alpha t}\right)
\end{equation}

This function has an asymptotic value, $\pi$, which accounts for the eventual value of the function after (infinite) practice. The parameter $\delta$ accounts for the total amount of change, and the rate parameter, $\alpha$, accounts for how quickly the function approaches asymptote. For modeling, $t$ ranged from 0 at the start of the experiment to 1 at the end of the experiment.

Each of the top-level parameters changed with time following the exponential learning function defined above and using link functions. 
\begin{align*}
	logit(p_0) &= f(t\mid\pi_{i,j,p_0}, \delta_{ijp_0}, \alpha_{i,j,p_0})+m_{kp_0}\\
	logit(p_{1\mid\neg 0}) &= f(t\mid\pi_{i,j,p_{1\mid\neg 0}}, \delta_{ijp_{1\mid\neg 0}}, \alpha_{i,j,p_{1\mid\neg 0}})+m_{kp_{1\mid\neg 0}}\\
	logit(\mu) &= f(t\mid\pi_{i,j,\mu}, \delta_{ij\mu}, \alpha_{i,j,\mu})+m_{k\mu}\\
	log(\phi-1) &= f(t\mid\pi_{i,j,\phi}, \delta_{ij\phi}, \alpha_{i,j,\phi})+m_{k\phi}\\
\end{align*}
The $m_k$ term is a random effect of stimulus k, modeled as drawn from normal distribution with mean zero and a standard deviation drawn from a half standard normal prior. Each of the remaining parameters of these exponential learning functions have a common offset and random effect of condition and of participant, where the random effects are indexed by condition, and participant, and these are modeled as drawn from a normal distribution with a common offset and standard deviation $\tau$. Using $\pi_{iju}$ as a representative example:
\begin{align*}
	\pi_{iju} &\sim \mathcal{N}(\theta_{\mu}+s_j, \tau_{\mu})\\
	\theta_{\mu} &\sim \mathcal{N}(0,\sigma)\\
	\tau_{\mu} &\sim \mathcal{N}^+(0,1)\\
	s_j &\sim \mathcal{N}(0,S)\\
	S &\sim \mathcal{N}^+(0,1)
\end{align*}

Priors for the common offset of the $\pi$ parameter are normal with mean zero and standard deviation $\sigma=3$ and are normal with mean zero and standard deviation $\sigma=2$ for $\delta$ and mean zero and standard deviation $\sigma=1$ for $log(\alpha-1)$. These priors were selected to be weakly informative \cite{gabry_visualization_2019} and to favor shrinkage toward a common mean when possible.

\section{Additional Result Details}
\subsection{Pairwise contrasts}
\begin{figure}[!tb] 
	\centering
	\includegraphics[width=\columnwidth]{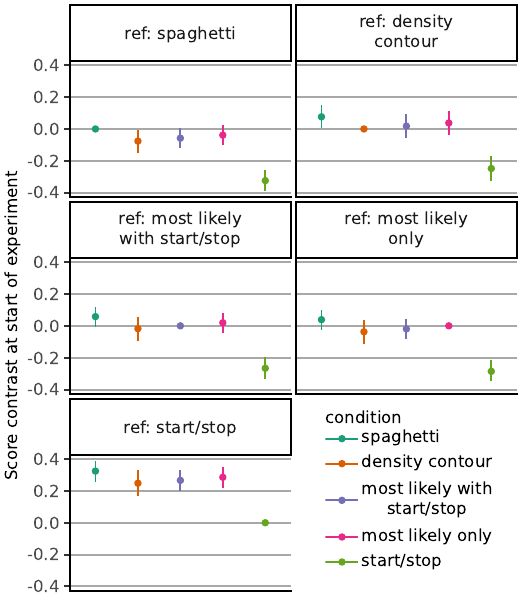}
	\caption{Expected marginal mean and 95\% credible interval of differences in performance at the start of Experiment 1. Each panel shows the difference between a reference condition and the other four conditions. }
	\label{fig-e1contrast-start}
\end{figure}

\begin{figure}[!tb] 
	\centering
	\includegraphics[width=\columnwidth]{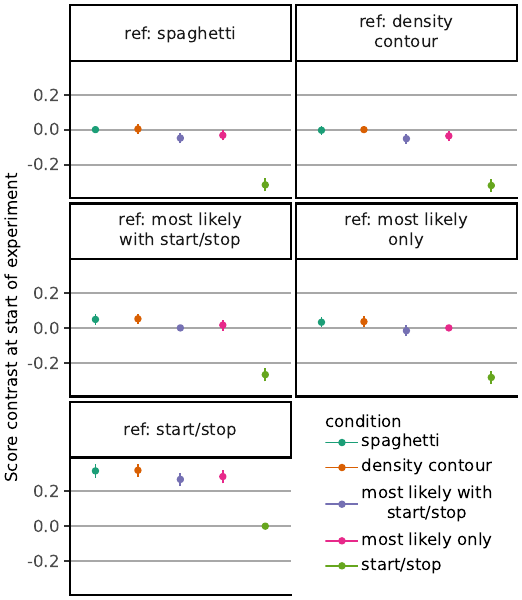}
	\caption{Expected marginal mean and 95\% credible interval of differences in performance at the end of Experiment 1. Each panel shows the difference between a reference condition and the other four conditions. }
	\label{fig-e1contrast-end}
\end{figure}

\begin{figure}[!tb]  
	\centering
	\includegraphics[width=\columnwidth, height=4in]{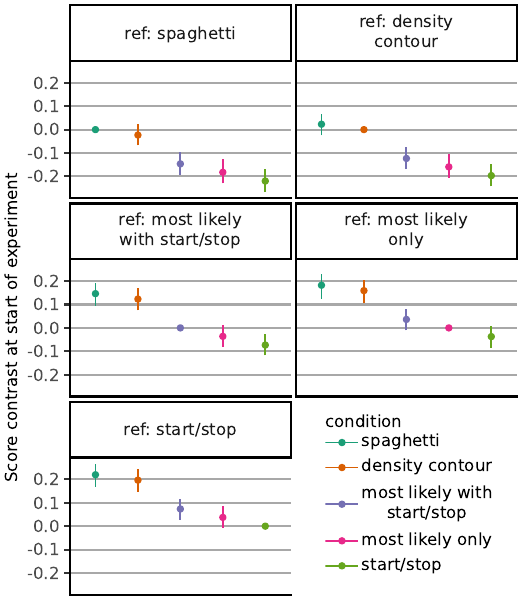}
	\caption{Expected marginal mean and 95\% credible interval of differences in performance at the start of Experiment 2. Each panel shows the difference between a reference condition and the other four conditions.}
	\label{fig-e2contrast-start}
\end{figure}

\begin{figure}[!tb]  
	\centering
	\includegraphics[width=\columnwidth, height=4in]{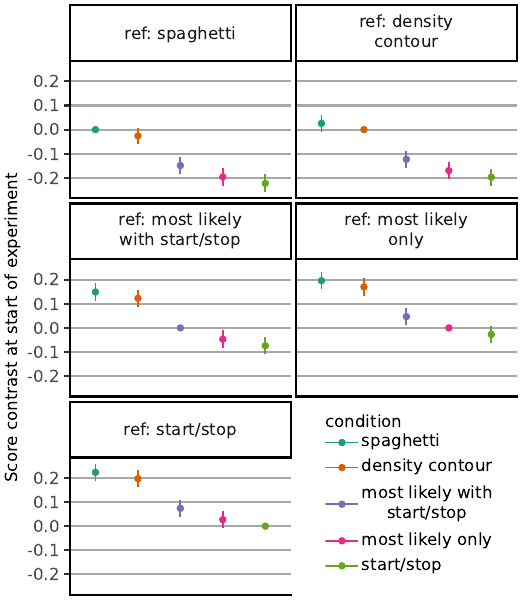}
	\caption{Expected marginal mean and 95\% credible interval of differences in performance at the end of Experiment 2. Each panel shows the difference between a reference condition and the other four conditions.}
	\label{fig-e2contrast-end}
\end{figure}

In the main text, we presented posterior summaries of expected marginal mean performance at the start and end of each experiment. Here, we show the posterior distributions of pairwise differences. Figures \ref{fig-e1contrast-start} and \ref{fig-e1contrast-end} show pairwise comparisons for the start and end of Experiment 1, respectively. Figures \ref{fig-e2contrast-start} and \ref{fig-e2contrast-end} show pairwise comparisons for the start end end of Experiment 2, respectively.

\subsection{Precision parameter}
\begin{figure}[tb] 
	\centering
	\includegraphics[width=\columnwidth]{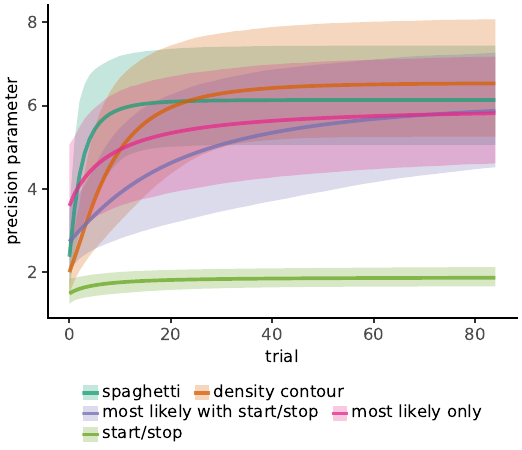}
	\caption{Precision parameter of the ZOIB model for Experiment 1. Heavy lines show posterior mean, and the light regions around the mean show 95\% credible intervals.}
	\label{fig-e1precision}
\end{figure}

Posterior summaries of the precision parameter, $\phi$ for Experiment 1 appear in Fig. \ref{fig-e1precision}. The posteriors are broad relative to the differences between conditions.

\begin{figure}[!tb] 
	\centering
	\includegraphics[width=\columnwidth]{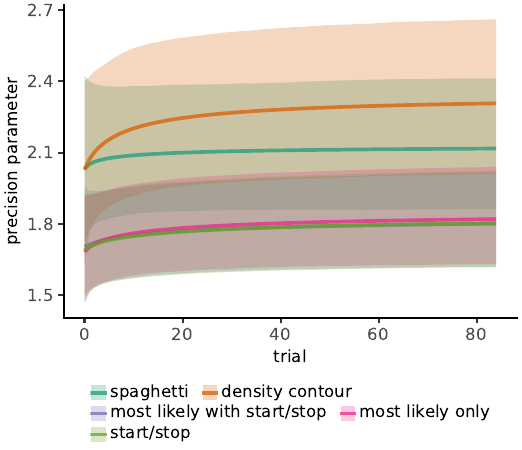}
	\caption{Precision parameter of the ZOIB model for Experiment 2. Heavy lines show posterior mean, and the light regions around the mean show 95\% credible intervals.}
	\label{fig-e2precision}
\end{figure}

Posterior summaries of the precision parameter, $\phi$ for Experiment 2 appear in Fig. \ref{fig-e2precision}. Overall, precision was low relative to precision in Experiment 1. This is consistent with the other evidence that the task in Experiment 2 was considerably more challenging.

\newpage

\vfill

\end{document}